\documentclass[preprint,11pt,3p]{elsarticle}

\usepackage{graphicx}
\usepackage{xcolor}
\usepackage{lineno,hyperref}
\modulolinenumbers[5]
\usepackage[draft]{microtype}
\usepackage{float}
\usepackage{amsfonts}
\usepackage{mathrsfs}
\usepackage{amsmath}
\usepackage{silence}
\hypersetup{colorlinks,citecolor=blue}
\usepackage{anyfontsize}
\usepackage[scr=boondox]{mathalpha}
\usepackage[T1]{fontenc}
\usepackage{lmodern}

\usepackage{color}
\begin{document}

\date{\today}

\begin{frontmatter}

\title{Epicyclic Dynamics and Stability of Particle Motion in Wormhole Spacetime}   

\author[label1]{Vinod Kumar Bhardwaj}
	\address[label1]{Department of Mathematics, GLA University, Mathura 281406, Uttar Pradesh, India}
	\ead{dr.vinodbhardwaj@gmail.com}

\author[label1]{Meenu Prajapati}
	\ead{meenuprajapati101@gmail.com}

\author[label2]{Saibal Ray}
	\address[label2]{Centre for Cosmology, Astrophysics and Space Science (CCASS), GLA University, Mathura 281406, Uttar Pradesh, India}
 \cortext[cor1]{Saibal Ray}
	\ead{saibal.ray@gla.ac.in}

\author[label3]{Ashish Rayal}
	\address[label3]{Department of Mathematics, School of Applied and Life Sciences, Uttaranchal University, Dehradun 248007, Uttarakhand, India}
	\ead{ashish1989rayal@gmail.com}

\date{Received: date / Accepted: date}

\begin{abstract}
We use the first-order epicyclic approximation to study the motion of a test particle in a wormhole spacetime. We examine the stability and periodic behavior of particle motion under tiny perturbations by breaking down the dynamics into radial and azimuthal components.  According to the stability analysis, bounded motion is supported by the effective force configuration whereas equilibrium is maintained by the balance of attracting and repulsive contributions. The related characteristic of epicyclic dynamics is confirmed by the sinusoidal and phase-shifted oscillations in the radial and azimuthal velocity profiles respectively. The resulting rotation curve resembles typical astrophysical systems, characterized by a sharp increase and subsequent flattening at larger radii. Moreover, the orbital paths under the $X$--$Y$ plane show multi-lobed, symmetric, as well as closed structures exhibiting the complex dynamical feature that the wormhole shape supports. These outcomes demonstrate that the first-order epicyclic approximation shows a consistent and effective framework to demonstrate particle motion in wormhole spacetimes, and indicate that such geometries can mimic physically valid gravitational potentials with a potentially observable signatures. 
\end{abstract}

\end{frontmatter}	



\section{Introduction} \label{sec:intro} 
Wormhole is assumed to be a tunnel between two white hole and black hole based on the conservation of energy and thus presents the most non-trivial solutions to the Einstein field equations of General Relativity (GR). In 1935, Einstein and Rosen \citep{einstein1935particle} first proposed such tunnels or bridges, sometimes known as the Einstein-Rosen bridge provides the earliest theoretical model of a wormhole. Later on, the term “wormhole” was coined by John Archibald Wheeler \citep{misner1957classical}, and now it has become a standard in gravitational astrophysics as well as cosmology.

Over the decades, extensive studies have been carried out to understand the geometry and physical implications of wormholes, particularly focusing on their traversability. Morris and Thorne \citep{morris1988wormholes,morris1988energy} were the first to theoretically investigate traversable wormholes and provided a framework for their construction within GR. Their pioneering work demonstrated that traversable wormholes require the violation of the null energy condition (NEC), which is the weakest among the classical energy conditions. Consequently, the violation of the NEC implies that all other classical energy conditions are also violated \citep{morris1988wormholes,morris1988energy,visser1995lorentzian,wheeler1955geons,wheeler1962universe,hawking1988wormholes,geroch1967topology}. Since ordinary matter satisfies these energy conditions, the existence of traversable wormholes necessitates exotic matter with unusual properties, as exemplified by Ellis-type wormholes \citep{ellis1973ether,ellis1979evolving,bronnikov1973scalar,kashargin2008slowly,kleihaus2014rotating,chew2016geometry}.

An important aspect in the study of traversable wormholes is the motion of test particles in their spacetime geometry. In particular, the analysis of geodesic motion provides insight into whether particles can pass through the wormhole throat and under what physical conditions. Several investigations have explored particle dynamics for different wormhole geometries and shape functions. For instance, Cataldo et al. \citep{cataldo2017traversable} studied test particle motion in Schwarzschild-like wormhole spacetime and showed that particles moving along radial geodesics reach the throat with zero tidal velocity in finite proper time, whereas those moving outward attain maximum velocity asymptotically. On the other hand, non-radial geodesics exhibit more complex behavior and may cross the throat only under specific constraints.

Wormholes are among the most fascinating, legitimate, and non-trivial solutions of GR. Motivated by these studies, in the present work, we investigate the geodesic motion of test particles around a traversable wormhole using the first-order epicyclic approximation. In this approximation, the particle motion is described as a small perturbation around a stable circular orbit, allowing us to analyze both radial and azimuthal oscillations. This approach is particularly useful for understanding orbital stability and the possible existence of closed or quasi-periodic trajectories in wormhole spacetimes.

To model the matter distribution supporting the wormhole geometry, we adopt the Hernquist density profile \citep{hernquist1990analytical}, which is widely used to describe dark matter halos in galaxies. This profile has also been considered in wormhole contexts \citep{ghosh2024anisotropic} due to its realistic astrophysical behavior. The density profile is given by
\begin{equation} 
\rho = \frac{\rho_{0}}{\frac{r}{a}(1+\frac{r}{a})^3},
\label{density}
\end{equation}
where $\rho_{0}$ denotes the central density and $a$ is the characteristic scale parameter.

Using this density profile, the active gravitational mass of the wormhole can be expressed as \citep{binney2011galactic}:
\begin{equation}
M(r) = 4 \pi \rho_{0} h^3 \int_{0}^{r} \rho ~ds,
\end{equation}
which may be recasted in the analytical form as follows:
\begin{equation}
M(r) = 2 \pi \rho_{0} a^4 \left(\frac{1}{a} - \frac{(a+2r)}{(a+r)^2}\right).
\end{equation}

It is worthwhile to mention that the active gravitational mass remains positive which implies that the wormhole can mimic the gravitational feature of a compact stellar object from an observational scenario. 

The corresponding gravitational potential can be provided as
\begin{equation}
\Phi(r) = - \frac{2 \pi G \rho_{0} a^3}{(r+a)}.
\end{equation}

The primary motivation of the present investigation is to analyze the orbital dynamics and stability of test particles under the influence of wormhole spacetime where we have employed the epicyclic approximation technique. By testing the radial and azimuthal velocity profiles, rotation curves, and particle trajectories our objective is to provide a comprehensive and plausible dynamical feature of particles under the galactic wormhole environment and examine the stability of such wormhole configurations. A few recent works, in the closely aligned thinking are available in the literature~\cite{chen2024dual,tursunali2025quasiperiodic,mustafa2025exploring,ashraf2025testing,lutfuouglu2026particle}. 

The work is outlined as follows: In section 2 we have provided a brief mathematical modeling of the wormhole solution whereas in sections 3 and 4 3 epicyclic approximation and equilibrium condition, respectively. Section 5 deals with the results and related discussions. In section 6, there are some concluding remarks on the present work and further studies including higher-order effects and observational implications.

\section{Mathematical Model of the Wormhole Solution}
The mathematical foundation for creating a traversable wormhole solution is briefly reviewed in this section before the particle dynamics around the shape are examined. We explore the impact of the Morris-Thorne type shape function and redshift function on the geodesic motion while going through the few available options. The metric for the static, spherically symmetric Morris-Thorne wormhole is 
\begin{equation} 
ds^{2} = - e^{2 f(r)} dt^{2} + \left( 1 - \frac{b(r)}{r} \right)^{-1} dr^{2} + r^{2} d\Omega^2,
\label{Einsteen}
\end{equation}
where $b(r)$ and $e^{\phi(r)}$ represent the wormhole's form function and redshift function, respectively, and $d\Omega^2 = d\theta^2 +  \text{sin}^2 d\phi^2$ represents the metric on the two-sphere $S^2$. The two angular coordinates in this case, $\theta$ and $\phi$, span from 0 to $\pi$ and 0 to 2$\pi$, respectively. 

It is noted that in order to ensure that there are no singularities or horizons in space, the redshift function must be finite everywhere. However, the redshift function and the shape function need to have the following characteristics:
Since the radial coordinate has a minimum at the wormhole throat (where $b_{0}$ be the throat radius), $b(b_{0}) = b_{0}$.
As a result, $r$ extends radially from $b_{0}$  to  $\infty$.
\begin{itemize}
    \item For $r > b_{0}$, $b(r)/r \leq 1$, meaning that the radial component of the metric $g_{rr} < 0$ (equality sign only holds at the throat),
    \item In order to guarantee the asymptotically flat geometry, $\frac{b(r)}{r} \rightarrow 0$  as $r$ approaches $\infty$,
    \item $\frac{b(r) - r b'(r)}{b(r)} > 0 \quad \text{for } r > b_0$, which is nothing but the \textit{flaring-out condition}.
    \item $b'(r) \leq 1 \quad \text{at }  r = b_0$.
\end{itemize}

Furthermore, $T^\nu_{\mu} = \mathrm{diag}(-\rho,\; p_r,\; p_t,\; p_t)$ gives the energy-momentum component of any anisotropic fluid by ignoring any source of matter coupling. Here, the fluid's energy density, radial pressure, and tangential pressure are represented by  $\rho$, $p_r$, and $p_t$, respectively. 

Now, the basic Einstein field equation computations for the geometry specified by Eq.~(\ref{density}) result in
\begin{eqnarray}
\frac{b'(r)}{r^{2}} = 8\pi \rho(r),
\label{shape_1}
\end{eqnarray}

\begin{eqnarray}
2\left(1 - \frac{b}{r}\right)\frac{f'}{r} - \frac{b}{r^{3}} = 8\pi p_{r}(r),
\label{pressure_r}
\end{eqnarray}

\begin{eqnarray} \label{pressure_t}
\left(1 - \frac{b}{r}\right)
\left[
f'' + \frac{f'}{r} + f'^2
- \left\{
\frac{b' r - b}{2r(r - b)}
\right\}
\left(f' + \frac{1}{r}\right)
\right]\\ \nonumber
= 8\pi p_{t}(r),
\end{eqnarray}

where differentiation with respect to $r$ is indicated by the prime. In the computation where $G = c = 1$, we took into account the natural units.

The tangential velocity is obtained from the flat rotation curve for the circular stable geodesic motion in the equatorial plane as \cite{landau1975classical,chandrasekhar1984mathematical}
\begin{equation}
  (v_{\phi})^2  =  r f'(r).
  \label{vphi}
\end{equation}

The DM region’s rotation curve profile is given in the following form:
\begin{equation}
  v_{\phi}^2 = 2 \pi G \rho_{0} a^4 \left[\frac{1}{a}-\frac{(a+2r)}{(a+r)^2}\right]. 
  \label{vphi2}
\end{equation}
 
By using the Eqs. (\ref{vphi}) and (\ref{vphi2}), we get the expression of the redshift function written as:
\begin{equation}
 f'(r) = \frac{-2a^3G \pi\rho_{0}}{a+r}.
\end{equation}

We are mainly concerned about the region of the halo’s center that depicts the behavior of galactic halo at center for the proposed wormhole.  However, for large  $r,~ f(r)$  is such that $e^{2f(r)} = B_{0} r^{\,l}$  where  $\,l$ = 2 $(v^{\phi})^{2}$ ) \cite{rahaman2008galactic,nandi2009features}.

Now using Eq.~(\ref{shape_1}), the shape function can be derived as:
\begin{equation}
 b(r) = \frac{-4a^4\pi \rho_{0} (a+2r)}{(a+r)^2} + C.    
 \end{equation}
 
Here, \( C \) denotes the integration constant. However, in particular, if the wormhole throat is assumed to coincide with the core radius, \( r = r_{0} \), the corresponding expression for the shape function can be obtained accordingly. Therefore, one may consider
\begin{align}
  \nonumber   b(r) & = \int_{r_{0}}^{r} 8 \pi r^2 \rho dr  +r_{0}  \\
  &=\frac{-4a^4\pi \rho_{0} (a+2r)}{(a+r)^2} + C,
\end{align}
where
\begin{equation}
 C = r_{0} + \frac{4 a^4 \rho_{0} \pi (a+2r_{0})}{(a+r_{0})^2}.  
\end{equation}

A closer examination of the flare-out situation, which once more depends on $b'(r)$, is made possible by determining the throat radius. By using Eqs. (\ref{density}), (\ref{shape_1}), (\ref{pressure_r}), and (\ref{pressure_t}), we can easily get \cite{prajapati2026possible}:
\begin{equation}
    b'(r) = \frac{8 \pi r^2 \rho_{0}}{(r/a)(1+r/a)^3}.
    \label{der_shape}
\end{equation}
\begin{align}
\nonumber
8 \pi p_{r} & =
\displaystyle 
\frac{4 a^{4} \pi (a + 2r)\rho_{0}}{r^{3} (a - r)^{2}}
\;+\;
\frac{4 a^{4} G \pi \left( \frac{1}{a} - \frac{a + 2r}{(a + r)^{2}} \right)\rho_{0}}
     {r^{3}}\\
     & \left( 
     1 + \frac{4 a^{4} \pi (a + 2r)\ \rho_{0}}{r (a + r)^{2}}
     \right),
\end{align}

\begin{align}
\nonumber 
8 \pi p_{t} & =\left( 
1 + \frac{4 a^{4}\pi (a+2r)\,\rho_{0}}{r (a+r)^{2}}
\right) \\ \nonumber 
& \; \Bigg[
\frac{
2 a^{4} G \pi \left( -\frac{2}{(a+r)^{2}} + 
\frac{2(a+2r)}{(a+r)^{3}} \right) \rho_{0}}{r^{2}} \\ \nonumber 
& \; -\; 
 \frac{
2 a^{4} G \pi \left( \frac{1}{a} - \frac{a+2r}{(a+r)^{2}} \right) \rho_{0}
}{r^{3}}\\& 
\;+\;\nonumber 
\frac{
4 a^{8} G^{2} \pi^{2} 
\left( \frac{1}{a} - \frac{a+2r}{(a+r)^{2}} \right)^{2} \rho_{0}^{2}
}{r^{4}}
\;-\;\\
&  \frac{
\left(
\frac{4 a^{4}\pi (a+2r)\rho_{0}}{(a+r)^{2}} 
+ 
\frac{8 a \pi r^{2} \rho_{0}}{\left(1-\frac{r}{a}\right)^{3}}
\right)
\left(
\frac{1}{r} + 
\frac{2 a^{4} G \pi \left( \frac{1}{a} - \frac{a+2r}{(a+r)^{2}} \right) \rho_{0}}{r^{2}}
\right)
}
{ 2 r \left( r + \frac{4 a^{4} \pi (a+2r)\rho_{0}}{(a+r)^{2}} \right)}
\Bigg].
\end{align}

In particular, for the Milky Way galaxy, $r_{0} = 9.11 kpc$ \cite{maccio2011halo} and $\rho_{0}$ = 0.0001. Substituting in Eq. (\ref{der_shape}), we get
\begin{equation*}
 b'(r) \approx  0.1206.    
\end{equation*}

\section{Epicyclic Approximation}
To find a solution for about $2$-dimensional elliptical orbits for particle  in the wormhole, we employ the epicyclic approximation and integrate the equation of motion. We get the coupled equations of motion using the approach outlined in \cite{rohlfs1977lectures}, a first-order epicyclic theory with a small, non-zero pattern speed for a rotating frame. The components of the equation of motion for a particle in cylindrical coordinates are as follows: $\ddot{\mathbf{R}}= -\nabla \Phi$, where
\begin{align} 
\hat{R}: \ddot{R} - R \dot{ \phi^2} &= -\frac{\partial \Phi}{\partial R},\label{eq_R}\\
\label{eq_Phi} {\hat{\phi}}: \frac{1}{R} \frac{d}{dt}(R^2 \dot{\phi}) &= -\frac{1}{R} \frac{\partial \Phi}{\partial \phi},\\
\end{align}

Assuming that the orbit deviates slightly from the circular orbit, i.e., $R(t) = R_{\rm 0} + R_{\rm 1}(t)$ , $\phi(t) = \phi_{\rm 0}(t)+ \phi_{\rm 1}(t)$ and using $\Phi(R,\phi) =  \Phi_{0}(R,) + \Phi_{1}(R,\phi) $, where $R_{\rm 1}(t)$, $\phi_{\rm 1}(t)$, and $\Phi_{1}(R,\phi)$ all denote the perturbation functions of the system.

The equation of motion can be simplified to get the equilibrium solution  as
\begin{align}
R_{\rm 0} \dot{\phi_{0}}^2 = \frac{d \Phi_{\rm 0}}{d R},  ~~~~ \dot{\phi_{\rm 0}} = \text{constant} = \Omega_{0}~~~~\text,
\end{align}
and hence the azimuthal frequency \(\Omega _{0}\), which is actually the unperturbed angular frequency, can be defined as
\begin{equation}
\Omega_{\rm 0}(R) \equiv \pm \sqrt{\frac{1}{R}\frac{d \Phi_{\rm 0}}{d R}} \Bigg |_{R= R_{0}},
\end{equation}
where $\phi_{0}(t) = \Omega_{0}t$. 
\begin{figure}
    \centering
    (a)\includegraphics[width=7.0cm,height=6.0cm,angle=0]{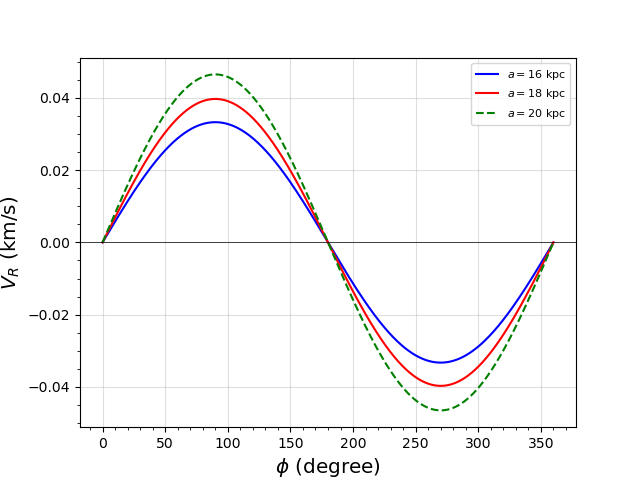}
     (b)\includegraphics[width=7.0cm,height=6.0cm,angle=0]{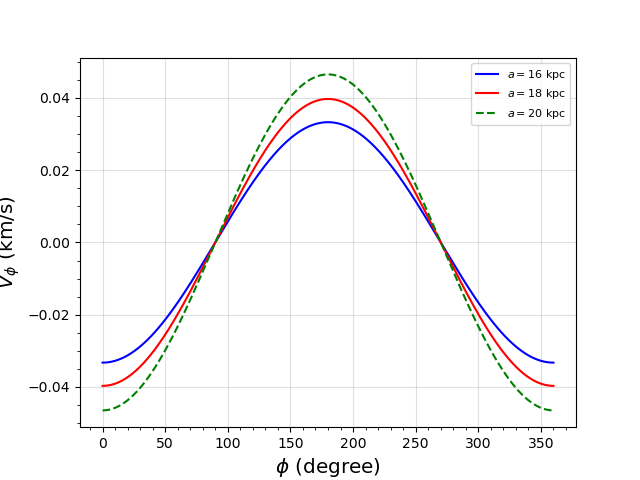}
    \caption{Variation of (a) radial velocity $V_r$ and (b) azimuthal velocity $V_\phi$ with azimuthal angle $\phi$ in the first-order epicyclic approximation. The radial component exhibits sinusoidal oscillations about zero, while the azimuthal component shows a phase-shifted behavior, confirming the coupled and periodic nature of particle motion in the wormhole spacetime.}
    \label{vR_velocity}
\end{figure}
It is to be noted that the RHS of equation (\ref{eq_R}) is obtained by using Taylor expansion for the unperturbed potential about the unperturbed orbit $R = R_{\rm 0}$ and keeping terms up to first-order in the small quantities, one can obtain
\begin{equation}
 \frac{\partial \Phi}{\partial R} \simeq R_{0} \Omega_{0}^2 + R_{1} \frac{\partial^2 \Phi_{0}}{\partial R^2 }\Bigg{|}_{R_0}.   
\end{equation}

After eliminating the higher order terms in small quantities, such as ($R_1,\phi_1$, etc.), the equations of motion become
\begin{equation}
\ddot{R_1}+ \Big{(} \frac{\partial^2 \Phi_0}{\partial  R^{2}} - \Omega_{0}^2 \Big{)} R_{1} - 2R_0 \Omega_0 \dot{\phi_1}  = - \Big{(} \frac{\partial \Phi_1}{\partial R}  \Big{)}_{R_0},
\end{equation}
\begin{equation}\label{eq:phi}
\ddot{\phi_1} + 2 \Omega_0 \frac{\dot{R_1}}{R_0} = - \frac{1}{R_0^2} \Big{(}\frac{\partial \Phi_1}{\partial \phi} \Big{)}_{R_0}.
\end{equation}

It should be noted that the above mentioned equations are based on the assumption that the unperturbed potential is axisymmetric and in equilibrium. Using the expression $\Phi_1(R,\phi) = \Phi(R) cos\phi$, the perturbation in \textit{R} and \textit{Z} as the perturbation potential is given as:
\begin{eqnarray}
\delta R = -\left( \frac{2\Phi}{R} + \frac{\partial \Phi}{\partial R} \right) R_0 \frac{\cos \phi_0}{\kappa^2 - \Omega_0^2}
\end{eqnarray}

Here, the epicyclic frequency and angular speed at $R_0$  are denoted as $\kappa$ and $\Omega_{0}$. Using Eq.~(\ref{eq:phi}), the perturbed azimuthal velocity $v_{\rm \phi}$ is determined by
\begin{equation} \label{eqn:R_0}
R_{0} \frac{d^2  \phi_{1}}{dt^2} + 2 \Omega_{0}  \frac{d R_{1}}{dt} = \frac{\Phi(R) \sin \phi_{0}}{R_{0}},
\end{equation}
and the net azimuthal velocity is given
\begin{equation}\label{eqn:v_phi}
v_{\rm \phi} = v_{\rm c} +R_{0} \frac{d \phi_{1}}{dt} + \Omega_{0} R_{1}.
\end{equation}
\noindent

The unperturbed circular velocity is $v_{\rm c}$, and the disturbed component is obtained by integrating equation (\ref{eqn:R_0}) $\delta v_{\rm \phi}$ as
\begin{equation}
\delta v_{\rm \phi} = - \left( \frac{\Phi(R) \cos\phi_{0}}{\Omega_{0} R_{0}} + \Omega_{0}  R_{1} \right),
\end{equation}
further radial velocity is given by:
\begin{equation}
v_{\rm R} = \frac{dR}{dt} = \frac{d(R_0+  R_{1})}{dt}.
\end{equation}

\begin{figure} 
    \centering
    \includegraphics[width=0.5\linewidth]{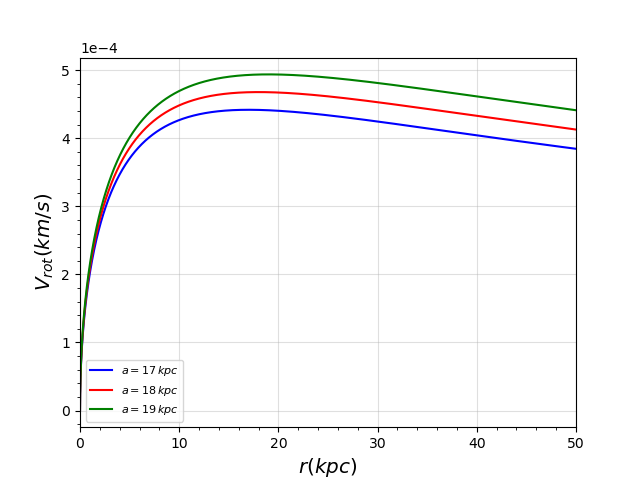}
    \caption{Rotation velocity $V_{\mathrm{rot}}$ as a function of radial distance $r$ obtained within the first-order epicyclic approximation. The profile exhibits a sudden increase at its smaller radii followed by a gradual flattening at larger length scale. This behavior resembles typical galactic rotation curves, indicating that the wormhole geometry can support stable orbital motion. Different curves correspond to varying values of the parameter $a$, where larger $a$ leads to slightly higher rotational velocities.}
    \label{V_rot}
\end{figure}

\section{Equilibrium condition}
\begin{figure}
    \centering
   (a) \includegraphics[width=7.0cm,height=6.0cm,angle=0]{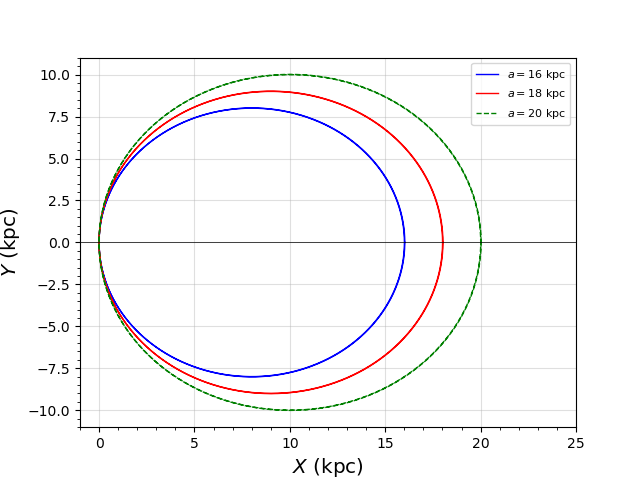}
   (b) \includegraphics[width=7.0cm,height=6.0cm,angle=0]{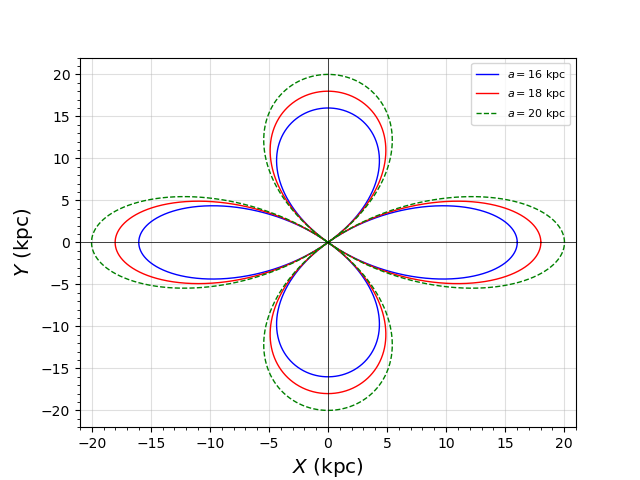} 
   (c) \includegraphics[width=7.0cm,height=6.0cm,angle=0]{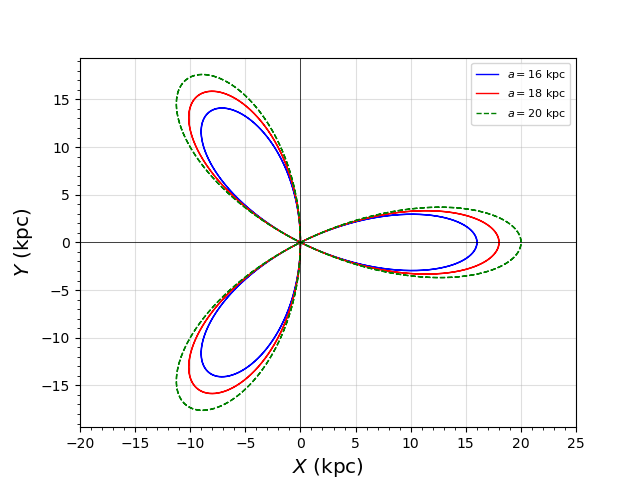}
   (d) \includegraphics[width=7.0cm,height=6.0cm,angle=0]{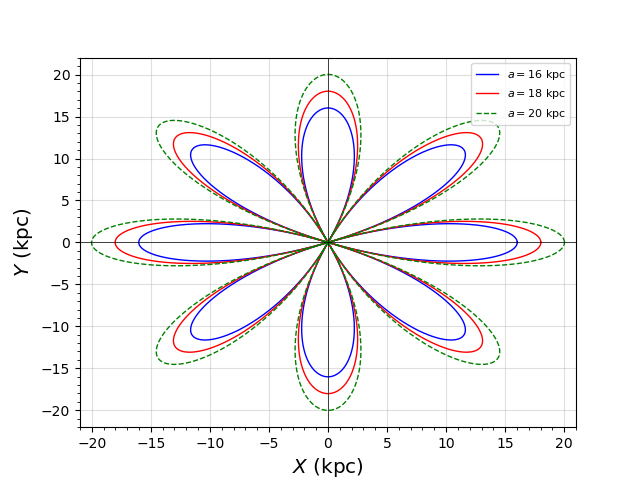}
    \caption{In the graphical plot we have exhibited trajectory of a test particle in the wormhole geometry as obtained using the first-order epicyclic approximation technique in the $X$--$Y$ plane. The orbits exhibit interesting features such as closed and symmetric structures with multi-lobed patterns arising from the coupling between the radial and azimuthal oscillations. In the plots different types of curves correspond to varying values of the parameter $a$. One can note that an increasing value of $a$ leads to a larger spatial extent of the trajectory and thus preserving its overall geometric structure.}
    \label{orbit} 
\end{figure}
The Tolman–Oppenheimer–Volkov (TOV) equation \citep{tolman1939static,oppenheimer1939massive} in its generalized form can be provided as
\begin{equation} \label{TOV}
    \frac{d p_r}{d r} + \frac{\nu'}{2} (\rho + p_r) + \frac{2}{r} (p_r - p_t) = 0.
\end{equation} 

The TOV equation (\ref{TOV}) for the anisotropic mass distribution in the galactic halo is rewritten as follows in accordance with Ponce de León's recommendation \citep{ponce1993limiting}:
\begin{eqnarray} \label{mass}
- \frac{M_G (\rho + p_r)}{r^2} e^{\frac{\lambda - \nu}{2}} - \frac{d p_r}{d r} + \frac{2}{r} (p_t - p_r) = 0
\end{eqnarray}
where the effective gravitational mass from the throat to a radius r is represented by 
\begin{equation}
M_G(r) = \frac{1}{2} r^2 e^{\frac{\nu - \lambda}{2}} \nu'.
\end{equation}
The above mass expression can be derived using Tolman-Whittaker mass formula \citep{chowdhury2025study} under the Einstein field equations. The equilibrium conditions in connection to gravitational ($F_{g}$) and hydrostatic ($F_{h}$) forces as well as an additional force resulting from the anisotropic character ($F_{a}$) of the matter are the necessary conditions for existence of natural formation of wormhole which are derived by the modified TOV equation (\ref{mass}). Therefore, Eq.~(\ref{mass}) above has the following form for equilibrium:
\begin{equation}  \tag{13}
F_g + F_h + F_a = 0,
\end{equation}

where the explicit forms are
\begin{equation}
F_g = - \frac{\nu'}{2} (\rho + p_r), 
\end{equation}

\begin{equation}
F_h = - \frac{d p_r}{d r},   
\end{equation}

\begin{equation}
F_a = \frac{2}{r} (p_t - p_r).
\end{equation}

\begin{figure}
    \centering
    \includegraphics[width=0.5\linewidth]{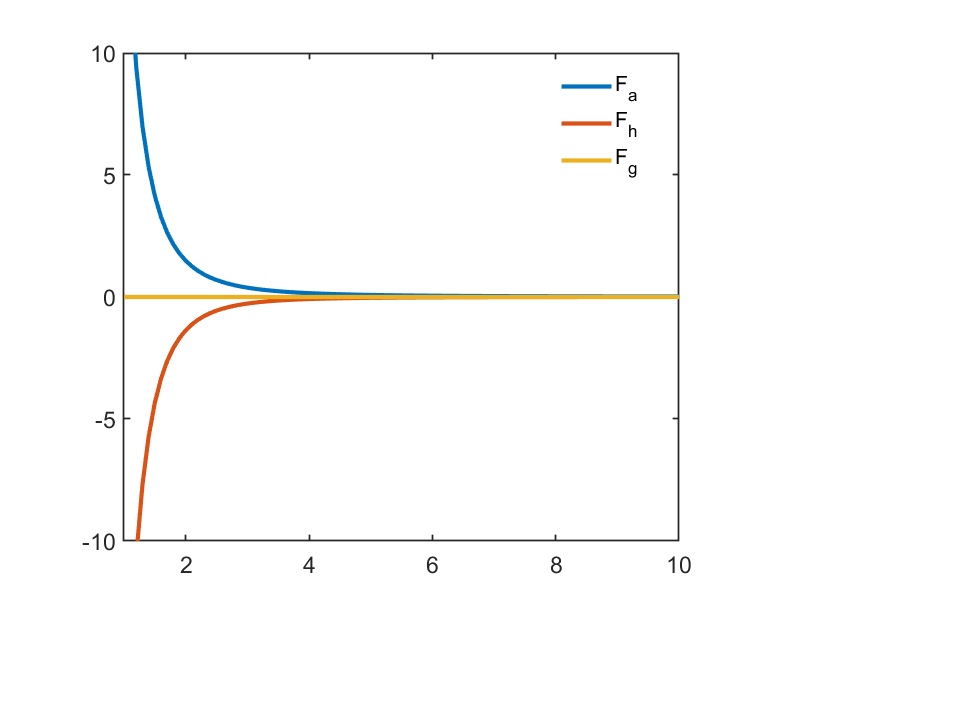}
    \caption{This graphical plot demonstrates three distinct forces which are acting on fluid elements in static equilibrium. This is plotted against the radial coordinate $r$ where value of $F_g$ is noticeably small.}
    \label{fig:placeholder}
\end{figure}

Figure \ref{fig:placeholder} displays the profiles of $F_{g}$, $F_{h}$, and $F_a$ for the galactic halo region's matter distribution. The graphic shows that the combined action of hydrostatic, gravitational, and anisotropic pressure forces can lead to the equilibrium stage. It should be noted that the value of $F_{g}$ is insufficient to keep the system balanced and the other two plots are located almost across from one another.
\section{Results and Discussions}
Using the first-order epicyclic approximation, we analyze the motion of a test particle in the wormhole spacetime by decomposing the dynamics into radial and azimuthal components. The behavior is examined for different values of the parameter $a$, which controls the characteristic scale of the system.

The variation of radial velocity $V_r$ with azimuthal angle $\phi$ shows a clear sinusoidal pattern, indicating periodic oscillations about the equilibrium orbit. As seen in Fig.~\ref{vR_velocity}, the amplitude of oscillation increases with increasing $a$, implying that larger values of $a$ allow stronger radial excursions. The symmetry of the curve about $V_r = 0$ confirms the stability of small perturbations in the radial direction.

Similarly, the azimuthal velocity $V_\phi$ (Fig. \ref{vR_velocity}) exhibits a phase-shifted oscillatory behavior. One can observe that the maximum azimuthal velocity occurs around $\phi \approx 180^\circ$, while all the minima do appear around $\phi \approx 0^\circ$ and $360^\circ$. This type of complementary feature in between $V_r$ and $V_\phi$ is satisfactory with epicyclic motion as the radial as well as angular components are coupled but out of phase.

The particle trajectories in the Cartesian coordinate system exhibit a closed and symmetric orbits which are characteristic of a epicyclic motion. We observe from Fig.~\ref{orbit}(a) and Fig.~\ref{orbit}(b) and Fig.~\ref{orbit}(c) a multi-lobed structural emergence. This essentially indicates a higher-order harmonic contributions to the motion. Explicitly, the number of lobes corresponds to the ratio of the radial to the angular frequencies which reflects resonance-like feature in the dynamic system.

One can observe that as the parameter $a$ goes to increase, the size of the orbit systematically expands while preserving its geometric feature. This obviously suggests that the parameter $a$ primarily scales the spatial extent of motion without significantly altering the qualitative dynamical behavior.
We note that in Fig.~\ref{orbit}(b), the orbital transition occurs into a three-lobed configuration, while Fig.~\ref{orbit}(c) exhibit roughly circular trajectories with a slight deviational features. These miniscule variations explain that the morphology of particle motion is highly sensitive to initial conditions as well as system parameters, even within the strict linear approximation based technique.

 In Fig.~\ref{V_rot}, we demonstrate the rotational velocity $V_{\text{rot}}$ as a function of the radial distance $r$. Here the feature is as follows: initially exhibits a rising profile at smaller distance followed by a gradual weakening at larger radii. This feature shows a close resemblance to rotation curves observed in astrophysical systems. This immediately suggests that the wormhole spacetime can mimic effective gravitational potentials similar to those found in galactic dynamics of halo region. This dependence on parameter $a$ demonstrate that higher values lead to slightly higher rotational velocities which indicates a stiffer effective gravitational influence.

The outcomes do confirm that the first-order epicyclic approximation successfully captures the essential attributes of particle motion in the wormhole spacetime such that the trajectories remain bounded and periodic, demonstrating dynamical stability under small perturbations. The emergence of multi-lobed orbits and flattened rotation curves essentially highlights the rich dynamical structure of the wormhole system. These behaviors indicate that wormhole geometries can support a stable, quasi-periodic motion similar to that observered in astrophysical discs and halo system which is significantly offering observable signatures.

\section{Conclusion}

In the present study, we have investigated the dynamical properties of a test particle under the environment of a wormhole spacetime. This we have performed  under a framework of the first-order epicyclic approximation technique, and thereafter (i) we start with the stability analysis, where the effective force components exhibit that the system admits a stable equilibrium configuration, (ii) the attractive force predominates at smaller radii and gradually flattens with increasing radial coordinate, while the net force  asymptotically approaches to zero.

Some of the salient features of the investigations are as follows:

(1) The radial velocity profile demonstrates a clearcut sinusoidal behavior as a function of the azimuthal angle and thus confirming periodic oscillations about the equilibrium orbit. On the other hand, the azimuthal velocity exhibits a phase-shifted oscillatory pattern relative to the radial component. This essentially demonstrates the coupled but out-of-phase nature of epicyclic motion. Altogether, these velocity profiles provide a proof of the existence of stable configuration and coherent particle dynamics in the spacetime of galactic wormhole.

(2) The rotation curve moreover supports the features: an initial rise in rotational velocity followed by a gradual weakening at larger distance and this behavior roughly analogous to the rotation curves as can be observed in astrophysical systems. This clearly suggests that the wormhole geometry can effectively mimic a realistic gravitational potential which is capable of sustaining stable orbital motion.

(3) The orbital trajectories in the $X-Y$ plane reveal a closed, symmetric and multi-lobed structures as characteristic of epicyclic motion. The variation in orbital shapes, ranging from near-circular to multi-lobed configurations, highlights the sensitivity of the system to parameter changes while maintaining overall stability and periodicity.

Overall, the results demonstrate that the first-order epicyclic approximation successfully captures the essential dynamical features of particle motion in wormhole spacetimes (vide Fig. 3). All these attributes such as stable orbits, realistic velocity profiles, and structured trajectories essentially indicate that such geometrical properties can support physically meaningful motion and thus motivating further studies which include higher-order effects and observational implications.

\section*{Data Availability}    
\noindent In the present research we have not reproduced any new data sets.

\section*{Conflict of Interest} 
\noindent The authors declare no conflict of interest in connection to any academic and financial matters.

\section*{Acknowledgment}
\noindent All the authors are grateful to the authority of the GLA University for providing us facility as well as motivating us to conduct research. The author SR would like to express sincere gratitude to the Inter-University Centre for Astronomy and Astrophysics (IUCAA) in Pune, India for providing the Visiting Research Associateship Programme under which a part of this work was carried out.

\bibliographystyle{unsrt}
\bibliography{sample}


\end{document}